\documentclass[aip,amsmath,apl,amssymb,reprint]{revtex4-2}
\usepackage{graphicx,color}
\usepackage[english]{babel}
\usepackage{bm}
\usepackage[utf8]{inputenc}
\usepackage[T1]{fontenc}
\usepackage{mathptmx}
\usepackage{etoolbox}
\usepackage[colorlinks=true,linkcolor=cyan,urlcolor=cyan,citecolor=cyan]{hyperref}
\usepackage{siunitx}
\usepackage{booktabs}
\renewcommand{\vec}[1]{\boldsymbol{#1}}

\newcommand{\Hone}{{\textit{H1}}}
\newcommand{\Htwo}{{\textit{H2}}}

\newcommand{\Done}{{\textit{D1}}}
\newcommand{\Dtwo}{{\textit{D2}}}

\long\def\comment#1{}

\makeatletter
\def\@email#1#2{%
 \endgroup
 \patchcmd{\titleblock@produce}
  {\frontmatter@RRAPformat}
  {\frontmatter@RRAPformat{\produce@RRAP{*#1\href{mailto:#2}{#2}}}\frontmatter@RRAPformat}
  {}{}
}%
\makeatother

\begin{document}
\title{Vibrational spectroscopy and microscopic identity of hydrogen-related defects in rutile GeO$_2$}

\author{F. Herklotz}
\email{frank.herklotz1@tu-dresden.de}
\affiliation{Faculty of Physics, TUD Dresden University of Technology, 01062 Dresden, Germany}
\author{E. V. Lavrov}
\affiliation{Faculty of Physics, TUD Dresden University of Technology, 01062 Dresden, Germany}
\author{A.R. Ansbro}
\affiliation{Department of Material Science and Engineering, University of Michigan, Ann Arbor, Michigan 48109, USA}
\author{X. Zhang}
\affiliation{Department of Material Science and Engineering, University of Michigan, Ann Arbor, Michigan 48109, USA}
\author{E. Kioupakis}
\affiliation{Department of Material Science and Engineering, University of Michigan, Ann Arbor, Michigan 48109, USA}
\author{J.T. Heron}
\affiliation{Department of Material Science and Engineering, University of Michigan, Ann Arbor, Michigan 48109, USA}
\author{Z. Galazka}
\affiliation{Leibniz-Institut f\"ur Kristallz\"uchtung, 12489 Berlin, Germany}

\begin{abstract}
Hydrogen-related defect centers in rutile $\text{GeO}_2$  single crystals grown by flux methods were investigated using Fourier-transform infrared absorption spectroscopy. In as-grown crystals, a dominant O--H local vibrational mode at $\sim$3200~$\text{cm}^{-1}$ reveals substantial unintentional hydrogen incorporation. Its universal presence across distinct flux systems and doping profiles points to a hydrogen complex formed with an intrinsic point defect, tentatively identified as a germanium vacancy. Thermal treatments in $\text{H}_2$, $\text{D}_2$, and mixed $\text{H}_2/\text{D}_2$ atmospheres induce additional O--H/O--D stretching modes originating from monohydrogen complexes. Polarization-dependent measurements establish that all observed O--H and O--D bonds reside within the $a\text{--}b$ crystallographic plane, demonstrating structural analogy with interstitial $\text{H}_i$ and $\text{OH--}X$ complex configurations in other rutile-structured oxides such as $\text{SnO}_2$ and $\text{TiO}_2$. Annealing studies demonstrate that a defect featuring an O--D stretch at 2300~$\text{cm}^{-1}$ possesses low thermal stability and high defect mobility, leading to its complete decay below 200~$^\circ\text{C}$ and subsequent trapping of liberated deuterium into $\text{OD--}X$ complexes. Combining first-principles calculations with comparisons to $\text{SnO}_2$, this center is assigned to isolated interstitial deuterium, $\text{D}_i$. The absence of its hydrogen counterpart, $\text{H}_i$, is explained by an isotope effect on the migration barrier, driving rapid room-temperature out-diffusion or trapping of the defect.
\end{abstract}

\maketitle

\section{Introduction}

Rutile germanium dioxide ($\mathrm{r}\text{-}\mathrm{GeO}_2$) has recently emerged as an exceptionally promising candidate for next-generation ultrawide-bandgap (UWBG) power electronics and optoelectronic devices. With a direct dipole forbidden band gap of $\approx 4.6$~eV,\cite{Stapelbroek_78_1} and a direct allowed band gap of $\approx 5.6$~eV \cite{Galazka_25_1} $\mathrm{r}\text{-}\mathrm{GeO}_2$ combines an ultra-large bandgap with superior physical properties that surpass those of conventional wide-bandgap materials such as $\beta\text{-}\mathrm{Ga}_2\mathrm{O}_3$, $\mathrm{SiC}$, and $\mathrm{GaN}$. Notably, $\mathrm{r}\text{-}\mathrm{GeO}_2$ exhibits a remarkably high isotropic carrier mobility,\cite{Bushick_20_1} a high theoretical Baliga figure of merit,\cite{Bushick_20_1} substantially higher thermal conductivity compared to $\beta\text{-}\mathrm{Ga}_2\mathrm{O}_3$,\cite{Emtenani_26_1,Rahaman_26_1,Chae_20_1} and balanced, relatively light effective masses for both electrons ($m_e^*$) and holes ($m_h^*$). Beyond its performance as an $n$-type transparent conducting oxide (TCO), a major theoretical advantage of $\mathrm{r}\text{-}\mathrm{GeO}_2$ over other UWBG oxides is its potential for ambipolar doping. While unipolarity severely restricts $p$-type conduction in $\beta\text{-}\mathrm{Ga}_2\mathrm{O}_3$, recent density functional theory (DFT) investigations have predicted that acceptor doping with group-III elements such as $\mathrm{Al}$, $\mathrm{Ga}$, or $\mathrm{In}$ can yield relatively shallow acceptor levels and may enable true $p$-type conductivity in $\mathrm{r}\text{-}\mathrm{GeO}_2$.\cite{Chae_19_1,Niedermeier_20_1,Chae_21_1,Lyons_23_1} Moreover, recent developments have demonstrated that rutile GeO$_2$ thin films can be produced on a large scale by various deposition methods, such as MOCVD,\cite{Rahaman_24_1} mist CVD,\cite{Takane_24_1} MBE,\cite{Chae_20_2} and PLD,\cite{Deng_22_1,Suzuki_25_1,Nagashima_25_1} further enhancing its potential for practical applications. However, realizing the full technological potential of both $n$-type and $p$-type $\mathrm{r}\text{-}\mathrm{GeO}_2$ relies on precise control over intrinsic and extrinsic defect states.

Optimizing charge-carrier transport in $\mathrm{r}\text{-}\mathrm{GeO}_2$ requires a comprehensive understanding of point-defect interactions, among which hydrogen represents a particularly vital yet complex species. Inadvertently incorporated during crystal growth, thin-film deposition, or post-growth thermal processing, hydrogen constitutes an omnipresent impurity across oxide semiconductor synthesis.\cite{Pearton_92_1,Pankove_91_1} Its presence in wide-band gap oxides critically dictates electronic properties, as it may introduce shallow donor states, passivate native defects, or form stable, electrically active or neutral defect complexes.\cite{Walle_00_1,Zunger_02_1,Walle_06_1} To elucidate these microscopic configurations, Fourier-transform infrared (FTIR) absorption spectroscopy targeting local vibrational modes (LVMs) serves as an indispensable diagnostic tool, enabling direct determination of the atomic symmetry, bonding orientation, and thermal dissociation kinetics of hydrogen-related defect centers.\cite{Pearton_92_1,Lavrov_09_1,McCluskey_12_1,Stavola_14_1}

While interest in $\mathrm{r}\text{-}\mathrm{GeO}_2$ is rapidly accelerating, the microscopic structure and vibrational dynamics of its hydrogen defects remain unexplored experimentally, lacking definitive spectroscopic assignments. Theoretical predictions have yielded contrasting pictures regarding its electronic behavior. Early DFT calculations suggested negative-$U$ behavior, positioning the (+/$-$) thermodynamic transition level roughly 0.5~eV below the conduction band edge—placing hydrogen near the deep-to-shallow transition regime.\cite{Li_14_1} This sets $\mathrm{r}\text{-}\mathrm{GeO}_2$ apart from related rutile oxides like $\mathrm{SnO}_2$ and $\mathrm{TiO}_2$, where hydrogen acts strictly as a shallow donor. Conversely, a subsequent DFT study argues that isolated interstitial hydrogen ($\mathrm{H}_i$) behaves exclusively as a shallow donor, remaining stable in the $+1$ charge state across the entire band gap.\cite{Chae_19_1} Despite differing electronic predictions, both computational models agree structurally: the $\mathrm{H}_i^+$ species forms an hydroxyl ion with hydrogen located in the open $c$ channels of the regular rutile lattice. The O--H bond lies within the $a\text{--}b$ crystallographic plane.

To bridge this gap between theory and experiment, we report a combined FTIR absorption and first-principles theory study investigating the local bonding environments, isotopic properties, and thermal stability of hydrogen centers in $\mathrm{r}\text{-}\mathrm{GeO}_2$. By subjecting samples to controlled thermal treatments in $\mathrm{H}_2$, $\mathrm{D}_2$, and mixed $\mathrm{H}_2/\mathrm{D}_2$ gas atmospheres, we identify and characterize the fundamental hydrogen-related defect complexes. These results provide the first experimental footprint of hydrogen incorporation in $\mathrm{r}\text{-}\mathrm{GeO}_2$, establishing a baseline to clarify its role in carrier compensation, dopant passivation, and thermal reliability in this material.

\section{Experimental and computational details}
\label{experimental}

The samples investigated in this study were prepared from synthetic $n$-type rutile $\text{GeO}_2$ ($\text{r-GeO}_2$) single crystals produced by two distinct growth techniques: top-seeded solution growth (TSSG) using a $\text{Na}_2\text{CO}_3\text{--}\text{K}_2\text{CO}_3$ flux, and unseeded solution growth employing a $\text{Li}_2\text{CO}_3\text{--}\text{MoO}_3$ flux system. These crystal types are hereafter referred to as ``(Na/K)'' and ``(Li/Mo)'', respectively.

Growth of the (Na/K) crystals was conducted at Leibniz-Institut f\"ur Kristallz\"uchtung in Pt crucibles using an inductively heated furnace. High-purity $\text{GeO}_2$ powder (5N) served as the starting charge, together with 4--6~mol\% of a $\text{Na}_2\text{CO}_3\text{--}\text{K}_2\text{CO}_3$ flux mixture (5N) acting as the solvent. For intentional acceptor doping with $\text{Al}^{3+}$ and $\text{Ga}^{3+}$ ions, $\text{Al}_2\text{O}_3$ and $\text{Ga}_2\text{O}_3$ powders were added in molar fractions of 0.05--0.2\% to the initial charge. The resulting single crystals had typical volumes of 2--6~$\text{cm}^3$. Following orientation by X-ray diffraction (XRD), the crystals were sectioned and mechanically polished into thin plates with a thickness of 0.5~mm, with surface normals aligned along either the crystallographic [001] or [110] axis. Further details of the TSSG growth procedure and crystal characterization are reported elsewhere.\cite{Galazka_25_1,Galazka_26_1}

Growth of the (Li/Mo) crystals was carried out at University of Michigan using $\text{Li}_2\text{CO}_3\text{--}\text{MoO}_3$ flux compositions with a Mo fraction of 40--41.5~mol\%.  This process yielded tetragonally shaped needle-like single crystals with surface normals aligned along the crystallographic [110] axis. Typical dimensions were $\sim$5~mm in length and 1--2~mm in thickness. Additional details regarding flux optimization, growth parameters, and structural properties are described elsewhere.\cite{Chae_22_1,Ansbro_26_1}

Hydrogen and deuterium were incorporated into the crystals by thermal annealing in $\text{H}_2$ and/or $\text{D}_2$ atmospheres. Treatments were performed at 350--550~$^\circ\text{C}$ for 1~h in sealed quartz ampoules (pressures of $\sim$0.5~bar at room temperature), followed by rapid quenching in water. Hydrogenation induced a thin Ge-rich surface layer, which was subsequently removed by chemical etching in aqua regia. Subsequent isochronal annealing treatments were conducted under an Ar atmosphere, followed by cooling to room temperature within $\sim$2~min.

Infrared (IR) absorption spectra were recorded using a Bomem DA3.01 Fourier-transform spectrometer equipped with a globar light source, a KBr beam splitter, and an InSb detector. The wave vector $\vec{k}$ of the incident IR beam was aligned parallel to the sample surface normal. Low-temperature measurements were performed in a continuous-flow helium cryostat equipped with inner ZnSe and outer KBr windows. Unless stated otherwise, the sample temperature was stabilized within 20--25~K, and spectra were collected with a spectral resolution of 1--2~$\text{cm}^{-1}$. Polarized absorption spectra were acquired using a wire-grid polarizer on a KRS-5 substrate. Baseline corrections and subtractions for residual $\text{CO}_2$ absorption features were applied to all displayed spectra.

First-principles calculations were performed with density-functional theory (DFT) using the Vienna Ab initio Simulation Package (VASP)~\cite{Kresse_96_1,Kresse_96_2}. The Perdew--Burke--Ernzerhof (PBE)~\cite{Perdew_96_1} exchange-correlation functional was used along with the projector augmented-wave (PAW) method~\cite{Kresse_99_1} for the treatment of core-valence interactions. The $3d$ electrons of Ge were treated explicitly as valence electrons. Wavefunctions were expanded into plane waves with a kinetic energy cutoff of \SI{700}{eV}. The structure of rutile $\text{GeO}_2$ was obtained by fully relaxing the atoms at fixed volumes and fitting the energy--volume relationship with the Rose--Vinet equation of state~\cite{Vinet_87_1}, resulting in lattice constants of $a = 4.489~\text{\AA}$ and $c = 2.908~\text{\AA}$. 

Positively charged interstitial hydrogen ($\text{H}_\text{i}^+$) in rutile $\text{GeO}_2$ was modeled using a periodic $2 \times 2 \times 3$ supercell containing \num{24} Ge atoms, \num{48} O atoms, and one H atom. Migration pathways were investigated using the climbing-image nudged elastic band (CI-NEB) method~\cite{Jonsson_98_1} with the climbing-image modification and improved tangent formulation~\cite{Henkelman_00_1,Henkelman_00_2} as implemented in the VTST toolkit. The path was constructed between endpoints with fully relaxed atomic coordinates, separated by one lattice translation along the $[001]$ direction. Force convergence criteria were 0.003 eV/\AA, 0.01 eV/\AA, and 0.01 eV/{\AA}  for the unit cell, the supercell endpoint, and the CI-NEB calculations, respectively. 

Subsequently, we used density functional perturbation theory (DFPT)~\cite{Baroni_01_1}, implemented in VASP, to study the phonon frequencies for H-related phonon modes both for the equilibrium geometry and for the transition state determined with the NEB calculations. For DFPT calculations, a \SI{700}{eV} plane-wave cutoff and a $\Gamma$-centered $3 \times 3 \times 3$ electronic $k$-point mesh were used, with electronic convergence tightened to $10^{-8}~\text{eV}$. H and D were treated with identical potentials with isotope masses of \num{1.008} and \num{2.014}~u, respectively. The zero-point vibrational contribution to the barrier energy was evaluated as $\Delta_\text{ZPE} = \frac{1}{2} \sum \hbar \omega_j^T - \frac{1}{2} \sum \hbar \omega_j^0$, where $\omega_j^T$ and $\omega_j^0$ represent the angular frequencies of hydrogen-related stable vibrational modes in the transition-state structure and in the equilibrium structure, respectively.

\section{Results and discussion}

\begin{figure}[htbp]
\centering
\includegraphics[width=0.49\textwidth]{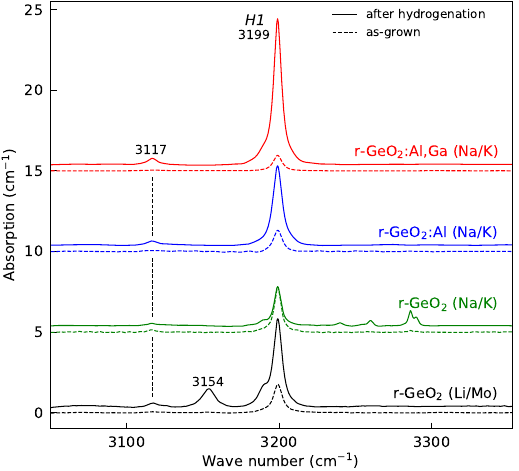}
\caption{IR absorption spectra in the spectral region of O--H stretching modes, recorded at 20~K for a representative set of [110]-oriented r-GeO$_2$ samples in their as-grown state (dashed lines) and after hydrogenation (solid lines). Black and green spectra correspond to nominally undoped crystals grown from $\text{Li}_2\text{CO}_3\text{--}\text{MoO}_3$ and $\text{Na}_2\text{CO}_3\text{--}\text{K}_2\text{CO}_3$ fluxes, respectively, whereas blue and red spectra denote intentionally Al-doped and (Al,Ga)-codoped crystals grown from the $\text{Na}_2\text{CO}_3\text{--}\text{K}_2\text{CO}_3$ flux, respectively (see Sec.~\ref{experimental}).}
\label{fig1}
\end{figure}

Figure~\ref{fig1} presents IR absorption spectra in the spectral region characteristic of O--H stretching modes, recorded for a representative set of r-GeO$_2$ crystals prepared by different growth methods. For each sample, spectra are shown for both the as-grown state (dashed lines) and following hydrogenation at 525~$^\circ\text{C}$ for 1~h (solid lines). The lower two sets of spectra correspond to nominally undoped (Li/Mo)- and (Na/K)-grown crystals (black and green, respectively), whereas the upper two sets were obtained from intentionally Al-doped and (Al,Ga)-codoped (Na/K) crystals (blue and red, respectively). All spectra were acquired using unpolarized light with the wave vector $\vec{k}$ aligned along the crystallographic [110] direction. This measurement geometry allows O--H stretching modes associated with all hydrogen-containing defects to be detected, irrespective of their orientation.

Several key observations emerge from the spectra in Fig.~\ref{fig1}. First, all as-grown samples exhibit a distinct O--H absorption feature at $\sim$3200~cm$^{-1}$, hereafter designated as \Hone. Throughout this work, the designation \Hone\ is used interchangeably to denote both the 3200~cm$^{-1}$ absorption feature and its underlying microscopic defect center. Second, hydrogenation introduces additional O--H absorption signatures while causing a substantial increase in the intensity of the \Hone\ feature. Notably, across all samples shown in Fig.~\ref{fig1} as well as our broader dataset, the \Hone\ peak at $\sim$3200~cm$^{-1}$ consistently dominates the vibrational spectrum. A secondary feature at 3117~cm$^{-1}$ is also detected in all hydrogenated samples, although its intensity remains significantly lower than that of \Hone. Growth-dependent differences manifest primarily through additional O--H modes of weak-to-moderate intensity: hydrogenated (Li/Mo) samples exhibit a characteristic absorption feature at 3154~cm$^{-1}$, which is consistently observed across all (Li/Mo) crystals but is systematically absent in the (Na/K) specimens. Conversely, the nominally undoped (Na/K) crystal display a cluster of weak absorption features in the range of $\sim$3240--3300~cm$^{-1}$ following hydrogenation, none of which appear in the (Li/Mo) material.

Taken together, these results demonstrate that the O--H vibrational spectrum of our r-GeO$_2$ crystals is generally governed by the dominant \Hone\ mode at $\sim$3200~cm$^{-1}$, accompanied by weaker sample-specific features that emerge after hydrogenation. In the following paragraphs, we characterize the individual defect centers in greater detail and discuss their microscopic origins.

In recent studies, the optical absorption cross section (relating the integrated absorption intensity of vibrational modes to the concentration of the absorbing species) was determined for several O--H defect species in rutile SnO$_2$, yielding values in the range of $1\text{--}2.7 \times 10^{16}$~cm$^{-2}$ for the interstitial hydrogen defect ($\text{H}_i$) and $\text{OH--Fe}$ or $\text{OH--Cr}$ centers.\cite{Herklotz_23_1,Herklotz_25_1} Assuming comparable absorption cross sections, we can obtain a rough estimate of the corresponding hydrogen defect concentrations for the O--H features observed in our rutile GeO$_2$ samples. From the data in Fig.~\ref{fig1}, we estimate an \Hone\ defect concentration on the order of $1\text{--}5 \times 10^{17}$~cm$^{-3}$ for the as-grown samples, confirming that a substantial amount of hydrogen is incorporated as an unintentional impurity during crystal growth. Following hydrogenation, $[\Hone]$ increases to approximately $5 \times 10^{17}\text{--}3 \times 10^{18}$~cm$^{-3}$, whereas the concentrations of the sample-specific defects responsible for the 3154~cm$^{-1}$ and $\sim$3240--3300~cm$^{-1}$ features fall in the mid-$10^{17}$~cm$^{-3}$ range.

The ubiquitous presence of \Hone\ across all r-GeO$_2$ crystals—regardless of growth technique or intentional doping—provides important clues regarding its chemical identity. Crucially, the flux systems employed for the growth of the (Li/Mo) and (Na/K) crystals ($\text{Li}_2\text{CO}_3\text{--}\text{MoO}_3$ and $\text{Na}_2\text{CO}_3\text{--}\text{K}_2\text{CO}_3$, respectively) involve distinct chemical elements. Although both solvent systems contain carbon, alkali carbonates ($\text{Li}_2\text{CO}_3$, $\text{Na}_2\text{CO}_3$, and $\text{K}_2\text{CO}_3$) decompose below the high growth temperatures (e.g., via $\text{Na}_2\text{CO}_3  \longrightarrow \text{Na}_2\text{O} + \text{CO}_2\uparrow$), driving carbon off as gaseous $\text{CO}_2$. The remaining liquid flux consists primarily of alkali suboxides and germanium oxide, leaving virtually no thermodynamic driving force for atomic carbon incorporation into the growing oxide lattice. We therefore rule out carbon as a constituent of the \Hone\ center. Alternatively, \Hone\ could stem from unintentional impurities originating from the crucible or residual contamination in the starting material, especially alkali metals. However, large ionic radii of Na$^+$ and K$^+$ compared to Ge$^{4+}$ will not cause their substitutional incorporation in the crystal lattice, perhaps at structural defects only. On the other hand, ionic radii difference between Li$^+$ or Mo and Ge$^{4+}$ is much smaller, therefore, Li and Mo may substitute Ge in the crystals lattice. However, this scenario is unlikely given that \Hone\ emerges as the dominant feature with comparable concentrations across all samples. Consequently, we propose that \Hone\ originates from a hydrogen complex formed with a native point defect, such as a germanium vacancy ($V_{\text{Ge}}$), which is predicted to be a shallow acceptor defect with low formation energy under O-rich conditions.\cite{Chae_19_1}

\begin{figure}[htbp]
\centering
\includegraphics[width=0.49\textwidth]{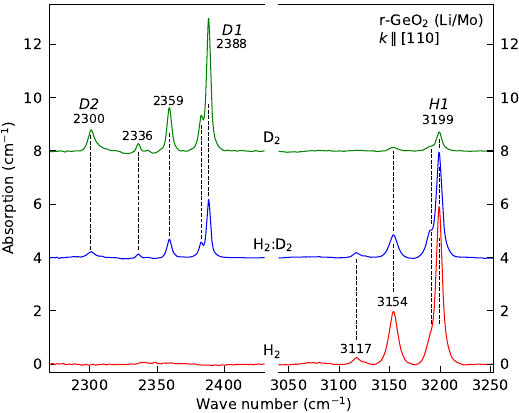}
\caption{IR absorption spectra in the O--H (right) and O--D (left) stretching-mode regions, recorded from a (Li/Mo)-grown rutile GeO$_2$ crystal subjected to thermal treatments in H$_2$ gas (red), D$_2$ gas (green), and a mixture of H$_2$ and D$_2$ gases (blue).}
\label{fig2}
\end{figure}

Figure~\ref{fig2} presents IR absorption spectra recorded for a (Li/Mo) r-GeO$_2$ sample following sequential hydrogenation/deuteration treatments at 525~$^\circ\text{C}$ for 1~h in H$_2$ (red line), D$_2$ (green line), and a 1:1 mixture of H$_2$ and D$_2$ (blue line). Between individual gas treatments, the crystal was subjected to high-temperature annealing at 850~$^\circ\text{C}$ for 16~h in an inert atmosphere to out-diffuse residual hydrogen species. The right side of the figure displays the spectral region characteristic of O--H stretching modes, whereas the left side presents the corresponding O--D stretching region.

Following annealing in H$_2$ gas, three main absorption features are observed in the O--H stretching region: the dominant \Hone\ line at $\sim$3200~cm$^{-1}$ and the secondary peak at 3117~cm$^{-1}$—both universally present across all hydrogenated r-GeO$_2$ crystals—alongside the 3154~cm$^{-1}$ feature specific to (Li/Mo) material. Treatment in D$_2$ gas produces a characteristic set of sharp absorption features in the O--D region, with prominent lines centered at $\sim$2300~cm$^{-1}$ (designated as \Dtwo) as well as at 2336, 2359, and 2388~(\Done)~cm$^{-1}$. The \Dtwo\ features will be the primary focus of later paragraphs and are not discussed here. The latter three lines exhibit a relative intensity distribution strikingly similar to that of the 3117, 3154, and 3199~cm$^{-1}$ features in the O--H region. These modes are downshifted relative to their O--H counterparts by factors ranging from 1.334 to 1.339, in close agreement with the harmonic isotopic frequency ratio $\sqrt{\mu_{\text{D}}/\mu_{\text{H}}} \approx 1.353$, where $\mu_{\text{H}}$ and $\mu_{\text{D}}$ denote the reduced masses of the $^{16}\text{O--H}$ and $^{16}\text{O--D}$ harmonic oscillators, respectively. This close correspondence confirms that the bands at 2388, 2359, and 2336~cm$^{-1}$ are the deuterium counterparts of the 3199~(\Hone), 3154, and 3117~cm$^{-1}$ features, respectively. The residual, weak O--H signals observed following deuteration are attributed to trace hydrogen retained in the bulk despite the intermediate high-temperature degassing treatment. 

We also note a weak additional peak in the O--D spectral region at $\sim$2383~cm$^{-1}$, located on the low-frequency shoulder of the \Done\ feature. Upon closer inspection, its O--H counterpart can be identified at $\sim$3191~cm$^{-1}$. Owing to the broader spectral linewidths of the O--H modes compared to their O--D analogues, the 3191~cm$^{-1}$ mode appears only as an unresolved shoulder on the dominant \Hone\ peak, whereas the 2383~cm$^{-1}$ feature is clearly resolved. Our complete dataset strongly indicates that the dominant \Hone\ (\Done) peak and its weak 3191~(2383)~cm$^{-1}$ side structure do not constitute a true doublet arising from a common defect, but rather stem from two distinct hydrogen-related defect species.

Finally, treatment of the crystals in a mixed H$_2$/D$_2$ atmosphere produces O--H and O--D spectra that are virtually identical to those obtained after the respective isotopically pure H$_2$ and D$_2$ treatments. No additional intermediate O--H or O--D modes emerge in the mixed-isotope spectra. This observation strongly suggests that all detected absorption lines originate from defect complexes containing only a single O--H (or O--D) unit, with no evidence for the formation of di- or multihydrogen centers.

The \Dtwo\ feature at $\sim$2300~cm$^{-1}$ exhibits remarkable behavior: no obvious O--H counterpart is detected in the corresponding O--H spectral region. Applying an isotopic frequency ratio of 1.335—consistent with the values obtained for the other hydrogen modes discussed above—the expected O--H counterpart should appear near 3070~cm$^{-1}$ following treatment in H$_2$ or mixed H$_2$/D$_2$ atmospheres. However, the spectra in this frequency range remain virtually featureless. 

We consider three potential explanations for this anomaly: First, the \Dtwo\ feature may not stem from a defect-related O--D stretching mode, but rather from electronic transitions or multi-phonon absorption. Second, the spectral linewidth of the corresponding O--H mode might be substantially broadened by local interaction dynamics, such as a Fermi resonance\cite{Fermi_31_1}. A similar phenomenon was recently reported in hydrogenated SnO$_2$, where the $\text{OH--Cr}_{\text{Sn}}$ complex produces a broad, featureless shoulder at $\sim$3210~cm$^{-1}$, whereas its isotopic counterpart $\text{OD--Cr}_{\text{Sn}}$ manifests as a sharp, well-defined peak at 2398~cm$^{-1}$.\cite{Herklotz_25_1} Third, the corresponding O--H center may be genuinely absent in the H$_2$-treated sample due to thermodynamic or kinetic constraints, whereas the O--D counterpart forms efficiently during D$_2$ and H$_2$/D$_2$ processing. 

As we demonstrate below, our experimental findings strongly support the third scenario. In this model, \Htwo\ and \Dtwo\ are highly mobile defect species; \Htwo\ undergoes rapid out-diffusion even at room temperature, whereas the slightly more stable \Dtwo\ complex remains trapped in the lattice over the timescale of days to weeks. 

\begin{figure}[htbp]
\centering
\includegraphics[width=0.49\textwidth]{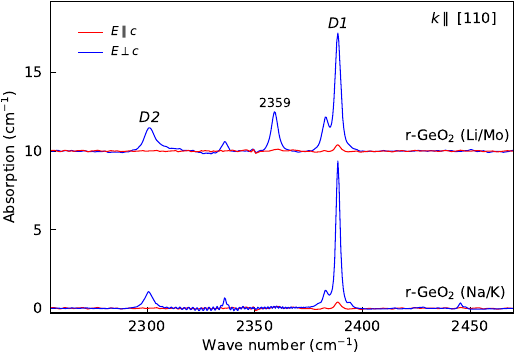}
\caption{Polarized IR absorption spectra in the region of O--D stretching modes, recorded from r-GeO$_2$ crystals grown using (Na/K) (bottom) and (Li/Mo) (top) fluxes following deuteration.}
\label{fig3}
\end{figure}

Further insight into the structural properties of the observed hydrogen defects is obtained from polarization-sensitive IR measurements. Figure~\ref{fig3} displays polarized IR absorption spectra recorded from (Li/Mo) and (Na/K) r-GeO$_2$ crystals (top and bottom panels, respectively) after deuteration at 525~$^\circ\text{C}$ for 1~h. All O--D features exhibit strong polarization perpendicular to the crystallographic $c$ axis. This orientation indicates that the O--D (and by extension, O--H) transition dipole moments reside predominantly within the $a\text{--}b$ plane of the rutile structure.

Such polarization characteristics match those established for generically labeled $\text{OH--}X$ defect complexes in other rutile-structured oxides, including SnO$_2$ and r-TiO$_2$.\cite{Oo_10_1,Bekisli_11_1,Herklotz_23_1,Koudriachova_04_1,Johnson_68_1,Hupfer_17_2} In those systems, a single hydrogen atom occupies energetically favorable interstitial channels along the $c$ axis and forms a bond with a nearest-neighbor oxygen atom lying in the same $a\text{--}b$ plane. Additional impurities or native lattice defects ($X$) located on nearby cation sites give rise to a family of structurally analogous $\text{OH--}X$ configurations. The polarized IR spectra presented here demonstrate that hydrogen incorporation in rutile GeO$_2$ favors similar geometric configurations, indicating that the observed O--H and O--D vibrational features stem from interstitial-like $\text{H}_i$ and/or $\text{OH--}X$ defect complexes.

\begin{figure}[htbp]
\centering
\includegraphics[width=0.49\textwidth]{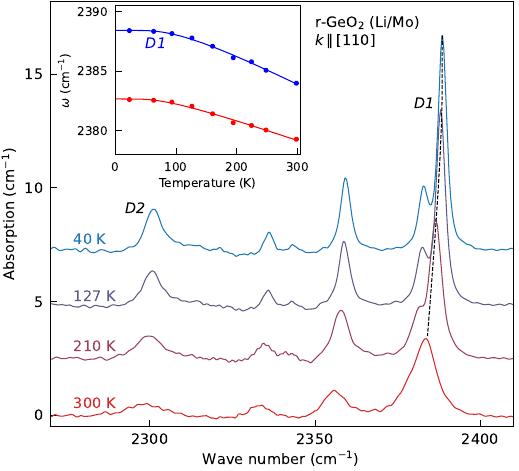}
\caption{IR absorption spectra in the region of O--D stretching modes, recorded at various temperatures for a (Li/Mo)-grown r-GeO$_2$ crystal following deuteration. The inset shows the peak positions of the 2388 (\Done) and 2383~cm$^{-1}$ features as a function of temperature.}
\label{fig4}
\end{figure}

Figure~\ref{fig4} presents temperature-dependent IR absorption spectra recorded for a deuterated (Li/Mo) r-GeO$_2$ sample (525~$^\circ\text{C}$, 1~h). As representative examples, the inset plots the peak positions of the 2388~(\Done) and 2383~cm$^{-1}$ modes as a function of temperature. All observed vibrational features shift monotonically toward lower frequencies with increasing temperature. Both the direction and magnitude of these frequency shifts are typical for $\text{OH--}X$ centers in rutile-structured host lattices,\cite{Katiyar_71_1,Bates_77_1} further supporting the structural assignments proposed above.

We note that $\text{H}_i$ and $\text{D}_i$ centers in rutile TiO$_2$ represent a notable exception to this standard behavior, exhibiting a complex multi-line vibrational spectrum with unconventional temperature dependence. In TiO$_2$, this effect is governed by a small-polaron model, where the donor electron of the $\text{H}_i$ (or $\text{D}_i$) center is self-trapped at various Ti sites adjacent to the O--H (or O--D) oscillator.\cite{Herklotz_11_2,Bekisli_12_1,Weiser_20_1} In contrast, no evidence for such polaronic charge-state transitions or associated spectral splitting is observed in the O--D spectra of rutile GeO$_2$ shown in Fig.~\ref{fig4}. The corresponding O--H spectral region likewise exhibits conventional temperature-dependent behavior (not shown).

\begin{figure}[htbp]
\centering
\includegraphics[width=0.49\textwidth]{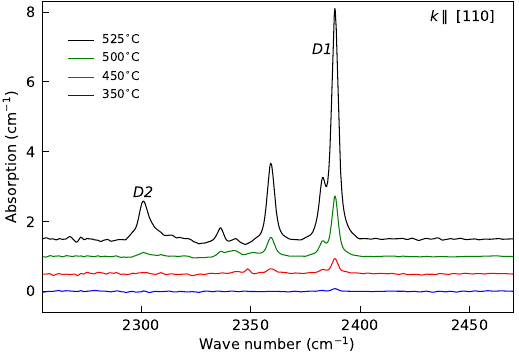}
\caption{IR absorption spectra in the O--D stretching-mode region, recorded from a (Li/Mo)-grown r-GeO$_2$ sample following sequential deuteration treatments for 1~h at the indicated temperatures.}
\label{fig5}
\end{figure}

Figure~\ref{fig5} presents IR absorption spectra from a (Li/Mo)-grown GeO$_2$ sample subjected to successive deuteration treatments at progressively higher temperatures. The O--D features remain below the detection limit after treatment at 350~$^\circ\text{C}$, become discernable following annealing at 450~$^\circ\text{C}$, and gain significant intensity at 500 and 525~$^\circ\text{C}$. To verify whether these hydrogen centers are confined to the surface or distributed throughout the bulk, a deuterated and etched sample was mechanically repolished to remove a $\sim$10-$\mu\text{m}$ layer from both surfaces. The absorption intensities remained essentially unchanged after polishing, confirming that the observed features represent true bulk defects distributed rather homogeneously throughout the sample.

\begin{figure}[htbp]
\centering
\includegraphics[width=0.49\textwidth]{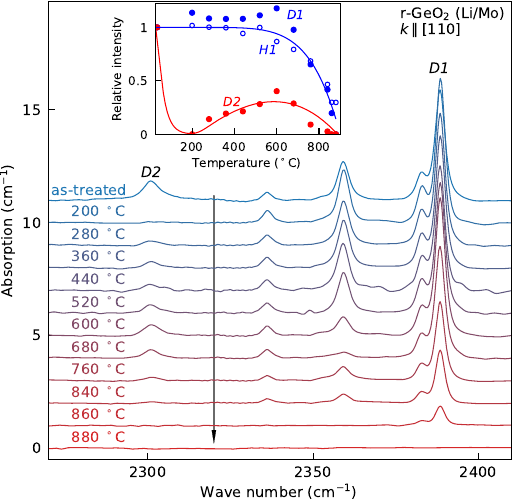}
\caption{IR absorption spectra in the spectral region of O--D stretching modes, recorded from a representative (Li/Mo)-grown rutile GeO$_2$ sample following treatment in a 1:1 mixture of H$_2$ and D$_2$ gas at 525~$^\circ\text{C}$ for 1~h (``as-treated'') and subsequent sequential annealing in Ar at the indicated temperatures. Inset: Normalized integrated absorption intensities of the \Hone\ (open blue), \Done\ (solid blue), and \Dtwo\ (solid red) features as a function of annealing temperature. Solid lines are guides to the eye.}
\label{fig6}
\end{figure}

Figure~\ref{fig6} shows IR absorption spectra in the O--D stretching-mode region recorded for a representative (Li/Mo)-grown r-GeO$_2$ sample following hydrogenation/deuteration in a 1:1 $\text{H}_2/\text{D}_2$ atmosphere and subsequent sequential annealing in an Ar atmosphere at elevated temperatures. The inset plots the integrated absorption intensities of the \Hone, \Done, and \Dtwo\ features—normalized to their initial ``as-treated'' values—as a function of annealing temperature.

In the as-treated state, the spectrum displays the prominent \Done\ (2388~cm$^{-1}$) and \Dtwo\ (2300~cm$^{-1}$) features, along with the weaker O--D modes at 2336, 2359, and 2383~cm$^{-1}$. The O--H region (not shown) exhibits the corresponding hydrogen counterparts, with the notable exception of \Dtwo, which lacks a detectable H-analogue (consistent with Fig.~\ref{fig2}).

Thermal annealing at 200~$^\circ\text{C}$ reveals a striking disparity in thermal stability between \Dtwo\ and the other vibrational modes: the \Dtwo\ signal completely disappears, whereas the remaining O--D features remain stable or slightly increase in intensity. This behavior demonstrates that \Dtwo\ possesses low thermal stability, reflecting either a low thermal dissociation barrier or high defect mobility. The slight increase in the intensity of \Done\ (and secondary weak modes) suggests retrapping of a fraction of the deuterium released during the dissociation of \Dtwo. This interpretation is consistent with the stability of the \Hone\ signal, which remains unchanged after annealing at 200~$^\circ\text{C}$; because \Htwo, the hydrogen counterpart of \Dtwo\, is absent in the initial state, no additional hydrogen is released to enhance \Hone.

Upon annealing at higher temperatures, a small fraction of the \Dtwo\ feature recovers, reaching a local maximum at 600~$^\circ\text{C}$. Further temperature increases induce a continuous decrease in all O--D vibrational modes, leading to complete signal loss by 880~$^\circ\text{C}$.

\begin{figure}[htbp]
\centering
\includegraphics[width=0.49\textwidth]{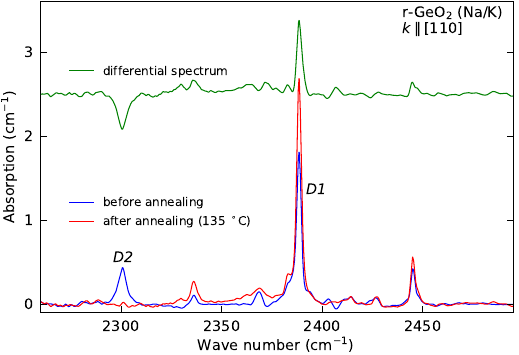}
\caption{IR absorption spectra in the spectral region of O--D stretching modes, recorded at 20~K from a deuterated (Na/K)-grown r-GeO$_2$ sample before (``as-treated'', blue) and after (red) low-temperature annealing at 135~$^\circ\text{C}$ for 30~min. The green curve represents the differential spectrum.}
\label{fig7}
\end{figure}

The thermal annealing behavior of the O--H and O--D vibrational modes was also investigated for (Na/K)-grown r-GeO$_2$ single crystals. Figure~\ref{fig7} presents representative O--D spectra recorded before (blue) and after (red) a low-temperature annealing step (135~$^\circ\text{C}$) of a deuterated sample (525~$^\circ\text{C}$, 1~h), along with the corresponding difference spectrum (green). Similar to the trends observed for the (Li/Mo) material, the \Dtwo\ signal present in the as-treated state completely disappears upon low-temperature annealing. Concurrently, the intensity of the \Done\ feature—and, less evident, those of the weaker O--D modes—increases noticeably. These results further corroborate the high mobility of the \Dtwo\ center and support the scenario in which migration or dissociation of \Dtwo\ leads to the thermal liberation of deuterium, which is subsequently retrapped to form \Done.

The structural, isotopic, and thermal properties of hydrogen-related defects in r-GeO$_2$ presented here exhibit striking similarities to those established for its structural analogue, SnO$_2$. As noted above, the O--H vibrational spectrum of hydrogenated SnO$_2$ is dominated by isolated interstitial hydrogen and a family of $\text{OH--}X$ complexes, in which a cation-substituting impurity $X$ traps the interstitial hydrogen unit. Because the hydrogen atom in these configurations resides in the interstitial $c$-channel and forms an O--H bond with a nearest-neighbor oxygen atom within the $a\text{--}b$ plane, the corresponding O--H stretching modes are strongly polarized perpendicular to the $c$ axis. The identical polarization behavior observed for all O--H and O--D modes in r-GeO$_2$ points to a directly analogous microscopic geometry for these defects.

A further parallel between SnO$_2$ and r-GeO$_2$ lies in the thermal stability of their hydrogen species. In SnO$_2$, isolated $\text{H}_i$ (characterized by an O--H mode at 3156~cm$^{-1}$) is absent in as-grown material but emerges upon hydrogenation, with its intensity governed by the availability of competing traps $X$. Holding at room temperature over several days—or annealing at mild temperatures ($\le$150~$^\circ\text{C}$)—causes a marked decline in the $\text{H}_i$ signal alongside a concomitant growth of the $\text{OH--}X$ features at 3200--3300~cm$^{-1}$. Upon subsequent annealing at higher temperatures, the $\text{H}_i$ mode partially recovers, reaching a local maximum near 600~$^\circ\text{C}$ before all O--H features monotonically decrease.

Drawing upon this close correspondence, our results strongly indicate that the \Dtwo\ feature at 2300~cm$^{-1}$ is associated with isolated interstitial deuterium ($\text{D}_i$) in r-GeO$_2$. This assignment is supported by two key arguments. First, the thermal annealing behavior of \Dtwo\ in GeO$_2$ closely mirrors that of $\text{H}_i$ (and $\text{D}_i$) in SnO$_2$, exhibiting low-temperature dissociation/out-diffusion, secondary trapping by nearby defects, and partial high-temperature recovery. Second, the vibrational frequency of the \Dtwo\ line (2300~cm$^{-1}$) is the lowest among all observed O--D modes in GeO$_2$, which is fully consistent with the behavior of isolated interstitial hydrogen in SnO$_2$, where the $\text{H}_i$ mode at 3156~cm$^{-1}$ lies well below the corresponding $\text{OH--}X$ complex features (3200--3300~cm$^{-1}$).

Assigning the 2300~$\text{cm}^{-1}$ feature to $\text{D}_i$ naturally explains why its hydrogen counterpart is not detected in the IR spectra: isolated $\text{H}_i$ is exceptionally mobile in $\text{r-GeO}_2$, facilitating rapid room-temperature migration and subsequent trapping by residual impurities or native defects. 

\begin{figure}[htbp]
\centering
\includegraphics[width=0.49\textwidth]{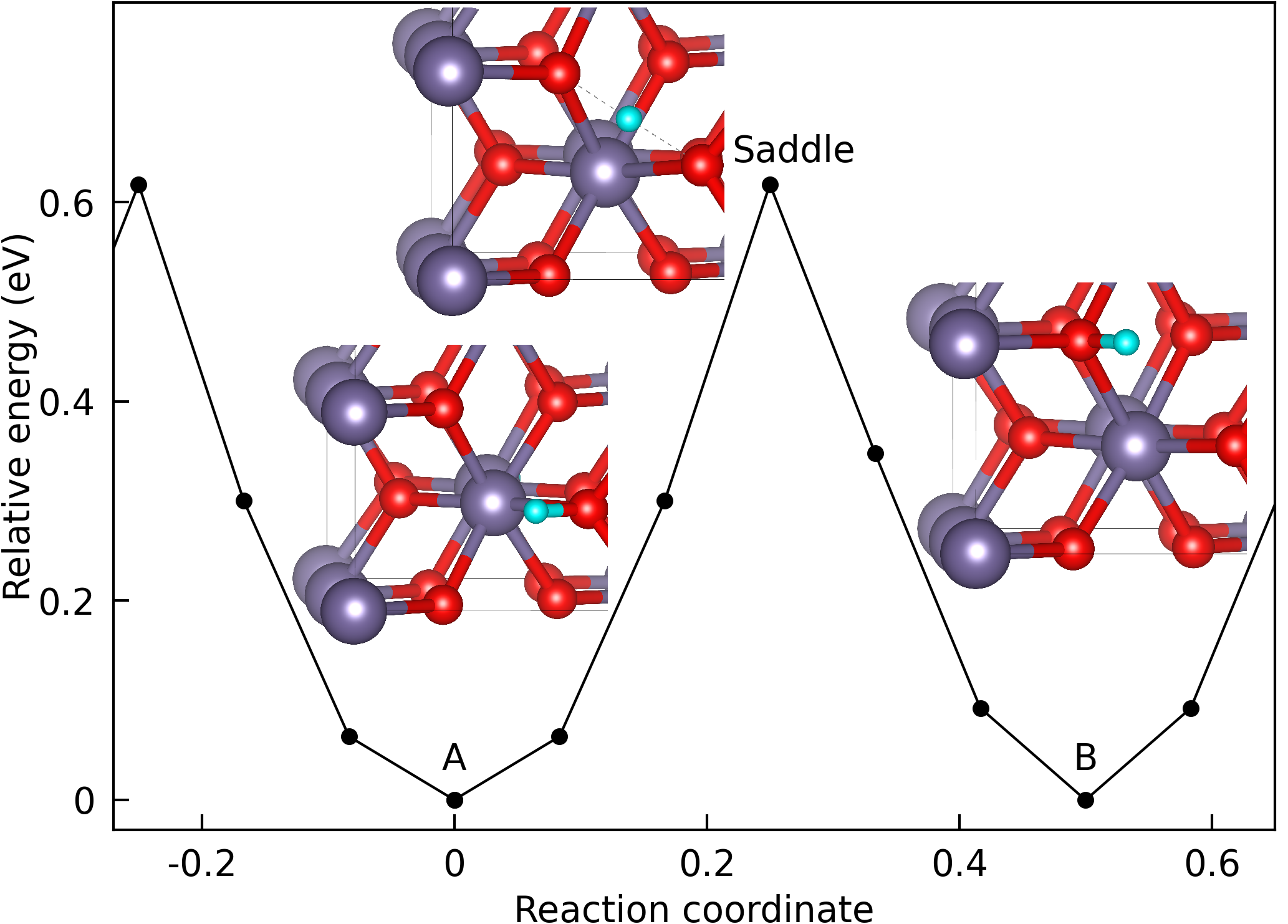}
\caption{Diffusion barrier plot for $\text{H}_\text{i}^+$ migration between equivalent O-bonded sites along the $c$-axis channel. Hydrogen interstitials take a path from the initial configuration (A) towards an adjacent oxygen atom (B). The diffusion barrier to the transition state (saddle point) is \SI{0.62}{eV} and corresponds to the H atoms being approximately halfway between successive O sites.}
\label{fig8}
\end{figure}

In order to verify this model, we performed DFT calculations on the hydrogen migration in r-GeO$_2$. Figure~\ref{fig8} illustrates a diffusion step of the hydrogen interstitial ($\text{H}_\text{i}^+$) along the $c$-axis channel. The CI-NEB profile reveals a diffusion pathway through adjacent oxygen atoms within the open $c$-lattice channel. The configurations A and B contain symmetrically equivalent O--H bonds with a length of 1.001~{\AA}, oriented within the $(001)$ plane. A hop from A to B moves hydrogen neighboring oxygen sites in successive $(001)$ planes, producing a displacement of approximately $c/2$ along $[001]$ together with a lateral motion and an approximately $90^\circ$ reorientation of the O--H bond within the $(001)$ plane. The path is consistent with the previously identified $\text{H}_\text{i}^+$ diffusion path in similar rutile structures such as $\text{SnO}_2$~\cite{Herklotz_23_1} and $\text{TiO}_2$~\cite{Hupfer_17_2}. The diffusion barrier is found to be \SI{0.62}{eV}, comparable to that in $\text{SnO}_2$ (\SI{0.59}{eV}~\cite{Herklotz_23_1}), and slightly larger than that in $\text{TiO}_2$~\cite{Hupfer_17_2}. The comparable energy scale supports a relatively low-barrier route for interstitial migration in $\text{GeO}_2$ that could facilitate redistribution along the $c$-lattice channel during annealing.

The zero-point correction was estimated using three H-related local vibrational modes at the minimum and two stable local modes at the saddle, with the frequencies listed in Table~\ref{tab:frequencies}. At the minimum, for both H and D, the high-frequency mode corresponds to the stretching of the O--H(D) bonds. The higher- and lower-frequency bending modes correspond to motion within and perpendicular to the $(001)$ plane, respectively. For D, the out-of-plane bending motion is distributed among three principal mixed modes with frequencies at \num{716}, \num{692}, and \num{652}~\SI{}{\text{cm}^{-1}}, and an arithmetic mean is used to obtain an effective frequency of \num{687}~\SI{}{\text{cm}^{-1}}. The calculated O--D stretching frequency of \num{2332}~\SI{}{\text{cm}^{-1}} agrees well with the experimentally observed $\text{D}_2$ feature near \num{2300}~\SI{}{\text{cm}^{-1}}. With these vibrational frequencies, the zero-point correction to the barrier is evaluated to be \SI{-0.15}{eV} and \SI{-0.11}{eV} for H and D, respectively, giving corrected barriers of \SI{0.47}{eV} and \SI{0.51}{eV} for H and D, respectively.

\begin{table}[htbp]
  \caption{Calculated H- and D-related vibrational frequencies for the equilibrium and transition-state structures. The lower-energy bending mode in the D-related minimum structure ($^*$) is obtained as the arithmetic mean of the three principal bending-related frequencies.}
   \begin{ruledtabular}
  \begin{tabular}{ccc}
    Isotope & Equilibrium & Stable transition-state \\
     & frequencies (\si{\text{cm}^{-1}}) & frequencies (\si{\text{cm}^{-1}}) \\ \hline \vspace{0.1cm}
    H & 3202, 1190, 909 & 1606, 1350 \\
    D & 2332, 864, 687$^*$ & 1149, 983
  \label{tab:frequencies}
  \end{tabular}
\end{ruledtabular}
\end{table}

The corrected migration barriers allow an approximate assessment of the isotope dependence of hydrogen transport. Taking the out-of-plane bending frequencies as estimates of the hopping attempt frequencies gives $\nu_\text{H} = 2.73 \times 10^{13}~\text{s}^{-1}$ and $\nu_\text{D} = 2.06 \times 10^{13}~\text{s}^{-1}$. Using the Arrhenius expression for the hopping rate, we obtain a hopping time $\tau$ of approximately \SI{2.9}{\mu s} for H and \SI{17.9}{\mu s} for D at \SI{300}{K}. Subsequently, the diffusion coefficient, $D$, is estimated by considering the hopping distance ($d$) along the $c$-axis of 1.45~{\AA}. The resulting values are $3.65 \times 10^{-15}~\text{m}^2/\text{s}$ for H and $5.86 \times 10^{-16}~\text{m}^2/\text{s}$ for D, corresponding to room-temperature diffusion distances of approximately \SI{5.1}{\mu m} and \SI{2.1}{\mu m} after \SI{1}{h}. At \SI{200}{^\circ C}, the corresponding distance is \SI{143}{\mu m} for H and \SI{76}{\mu m} for D after a \SI{1}{h} anneal. While the estimated diffusion distances are smaller than the nominal sample thickness of \SI{0.5}{mm}, the annealing behavior of interstitial hydrogen in our GeO$_2$ crystals is likely strongly governed by short-range migration and subsequent trapping at nearby defects instead of an actual outdiffusion. The calculations, however, qualitatively support the conclusions that H migrates efficiently at room temperature while D needs slightly elevated temperatures, due to their different zero-point motion energies.

To definitively confirm and refine the structural models proposed for the hydrogen centers in this study, further comprehensive experimental and theoretical investigations are required. Stress-induced dichroism, a well-established technique for probing defect symmetries in semiconductors, has recently been successfully applied to identify $\text{H}_i$ and $\text{OH--}X$ centers in $\text{SnO}_2$;\cite{Herklotz_23_1,Herklotz_25_1} it may prove particularly fruitful in $\text{r-GeO}_2$ to corroborate the assignment of the 2300~$\text{cm}^{-1}$ mode to interstitial hydrogen. Additionally, targeted element-specific chemical analyses, such as secondary-ion mass spectrometry (SIMS), could clarify the involvement of specific impurities in these defect complexes. Finally, re-evaluating electron paramagnetic resonance techniques—initially applied to $\text{r-GeO}_2$ in early studies\cite{Bossoli_79_1,Bossoli_82_1}—on modern, high-purity single crystals could yield crucial insights into the charge-trapping dynamics of both native defects and impurity-related complexes.

An essential step toward establishing the functional role of hydrogen in $\text{r-GeO}_2$ involves electrical transport characterization of hydrogenated samples. All nominally undoped, Al-doped, and (Al,Ga)-codoped $\text{r-GeO}_2$ single crystals examined in this work were electrically insulating or semi-insulating, with room-temperature resistivities exceeding $10^8~\Omega\text{ cm}$. Subsequent hydrogenation treatments did not produce measurable $p$- or $n$-type conductivity. In contrast, Sb-doped $\text{r-GeO}_2$ crystals exhibit very high free-electron concentrations,\cite{Galazka_25_1} demonstrating that efficient $n$-type conduction with negligible carrier compensation is achievable. These contrasting behaviors underscore the necessity of thoroughly understanding shallow defects and compensation mechanisms in $\text{r-GeO}_2$. Based on our findings, the \Hone\ complex and the $\text{H}_i$ center represent two key hydrogen defect species that warrant priority in future investigations.

\section{Conclusion}

In summary, FTIR spectroscopy and first-principles theory were employed to resolve the microscopic identity, structural geometry, and thermal stability of hydrogen-related defects in rutile $\text{GeO}_2$. Unintentional hydrogen incorporation is dominated by a 3200~$\text{cm}^{-1}$ center (\Hone) linked to native $V_{\text{Ge}}$ defects, while post-growth hydrogenation introduces a family of additional monohydrogen species. All identified O--H and O--D dipoles reside strictly within the $a\text{--}b$ plane, confirming an interstitial-like OH--$X$ geometry analogous to rutile $\text{SnO}_2$ and $\text{TiO}_2$. 

Tracking the low-temperature kinetics of an O--D center exhibiting a \SI{2300}{cm^{-1}} stretch mode (\Dtwo) establishes its identification as isolated interstitial deuterium ($\text{D}_i$). Its high mobility—evidenced by a calculated, zero-point-corrected migration barrier of \SI{0.51}{eV} for jumps along the $c$-axis between symmetrically equivalent nearest-neighbor sites—leads to complete annealing below \SI{200}{^\circ C}. The released deuterium is subsequently retrapped into more thermally stable $\text{OD--}X$ complexes. The complete absence of isolated $\text{H}_i$ highlights a pronounced kinetic isotope effect, wherein a lower effective migration barrier (0.47~eV) enables rapid room-temperature diffusion and defect passivation for hydrogen relative to deuterium. Together, these findings establish a fundamental baseline for understanding hydrogen defect dynamics, dopant passivation, and electrical stability in rutile $\text{GeO}_2$-based ultrawide-bandgap electronics.

\begin{acknowledgments}
This work was funded by the Deutsche Forschungsgemeinschaft (Grant No. LA 1397/21). Growth of undoped, and Al or (Al,Ga)-doped rutile-GeO$_2$ single crystals by the TSSG method at IKZ was financially supported by the Leibniz-Gemeinschaft (Senatsausschuss Wettbewerb--SAW, Germany) project under grant number K417/2021. X. Z. , E. K., A.R.A, and J.T.H were supported by the National Science Foundation through grant 2328701, which is supported in part by federal agency and industry partners through the Future of Semiconductors (FuSe) program. Computational resources were provided by Anvil at Purdue University through allocation DMR200031 from the ACCESS program, supported by U.S. National Science Foundation grants 2138259, 2138286, 2138307, 2137603, and 2138296.  The authors thank Dr. Tobias Schulz from Leibniz-Institut f\"ur Kristallz\"uchtung for critical reading of the paper.
\end{acknowledgments}

\end{document}